\documentclass[sigconf]{acmart}
\usepackage{popets}
\usepackage{listings}
\usepackage[table]{xcolor}
\usepackage{multirow}
\usepackage{hhline}
\usepackage{booktabs}  

\setcopyright{popets}
\copyrightyear{YYYY}

\acmYear{YYYY}
\acmVolume{YYYY}
\acmNumber{X}
\acmDOI{XXXXXXX.XXXXXXX}
\acmISBN{}
\acmConference{Proceedings on Privacy Enhancing Technologies}
\begin{document}

\title[]{Privacy Signals in Developer Narration}

\author{Sarah Santos}
\affiliation{%
  \institution{Carnegie Mellon University}
  \city{Pittsburgh}
  \state{Pennsylvania}
  \country{USA}}

\author{Thomas Norton}
\affiliation{%
  \institution{Fordham University}
  \city{New York}
  \state{New York}
  \country{USA}}

\author{Aniket Kesari}
\affiliation{%
  \institution{Fordham University}
  \city{New York}
  \state{New York}
  \country{USA}}

\author{Travis Breaux}
\affiliation{%
  \institution{Carnegie Mellon University}
  \city{Pittsburgh}
  \state{Pennsylvania}
  \country{USA}}

\renewcommand{\shortauthors}{Santos et al.}

\begin{abstract}
Do privacy impact assessments (PIAs) help software comply with legal requirements, or do they invite confusion between lawyers and developers? Many organizations rely on on PIAs to determine what kinds of personal information are collected, processed, and shared, and where such data is stored. However, even a seemingly straightforward question like ``does this piece of data constitute personally identifiable information'' can spark considerable friction between privacy lawyers and developers. This confusion stems in part from (a) ambiguity in legal definitions, and (b) vagueness in the technical descriptions of how software operates. In this paper, we develop a method for analyzing first-hand accounts of developers describing the operations of their software (\textit{developer narration}) for evidence of \textit{privacy signals}: understated and non-obvious indications that a software operation may collect, process, store, or disclose personal information. These signals can be used by lawyers to raise questions to probe further into unstated technical details or to introduce good design practices aimed at mitigating or reducing privacy threats. Across 182 data types extracted from 370 minutes of developer narration, we show that reasoning trajectories can improve developer-lawyer communication and clarify whether technical software processes constitute personal information under the California Consumer Privacy Act. Our method and findings point toward a more general approach for achieving effective legal requirements engineering via LLM-assisted translation between lawyers and engineers in real-world cases.   
\end{abstract}


\maketitle

\section{Introduction}

Compliance with privacy definitions is becoming an increasingly important aspect of requirements engineering, particularly in software contexts. Organizations have turned to privacy impact assessments (PIA) as a tool to identify and mitigate how design decisions might affect consumer privacy~\cite{Cla11}.\footnote{Related legal instruments include the data protection impact assessment that the EU General Data Protection Regulation requires for processing likely to result in a high risk to individuals~\cite{GDPR}, and the risk assessment that the California Consumer Privacy Act's implementing regulations have required before a business begins processing that presents significant risk to consumers' privacy~\cite{CCPARegs}. We use \textit{PIA} to refer to these instruments generally.} PIAs may be used for either proposed or existing systems, and are often conducted as a check-list questionnaire followed by a consultation between an assessor like an attorney and a developer ~\cite{FSM+21,PH17}.

Common criticisms of PIAs include that they are complicated to conduct and time consuming~\cite{FWB+20,IBR23}, that the steps are abstract and generic or not contextualized for specific products and services~\cite{FWB+20}, and PIA success depends on the skill and experience of the assessor and their direct access to product managers \cite{PH17}. In a recent survey by the authors, U.S. privacy attorneys report that privacy requirements are flowing to engineering teams, but evidence of requirements comprehension is not returning back to the legal teams. Only 25\% of attorneys surveyed agree that engineering teams can explain why software design satisfies privacy requirements. In addition, a key challenge reported by privacy attorneys during in-depth interviews is that ``technology concepts may only be understood superficially and must be grounded in terms of data life cycles and how the technology operates'' and that engineers frequently report confusion around the boundary and applicability of the legal term \textit{personal  information} or its various articulations across relevant legal frameworks~\cite{NB25}. Lawyers generally think about legal intent as invoking certain principles and norms to ``apply'' the law, whereas developer intent focuses on technical solutions to problems independent of these considerations. This difference in intent can lead to mistranslations between lawyers and developers. This study examines whether LLMs can address this translation issue by accurately predicting legal and technical intent, and assessing where mispredictions may raise issues of alignment.

In this paper, we report findings of a study to support attorney-engineering communication by measuring privacy signals in developer descriptions of their software operations, which we call \textit{developer narration}. We examine narration at two levels of abstraction: \textit{general narration} that may be shared with non-developers, e.g., privacy attorneys or auditors, and \textit{technical narration} obtained through developer walk-throughs of their code. The findings include an evaluation of an automated method to extract data types from narration, classify the types with regard to potential privacy risk using a privacy ontology, and generate reasoning trajectories using large language models. These reasoning trajectories identify hypotheticals that lead to the data being classified as either personal or non-personal under a standard legal definition. In this study, we use the definition of ``personal information'' in the California Consumer Privacy Act of 2018, as amended by the California Privacy Rights Act of 2020 (CCPA)~\cite{CCPA}.

\begin{figure*}
    \centering
    \includegraphics[width=0.8\linewidth]{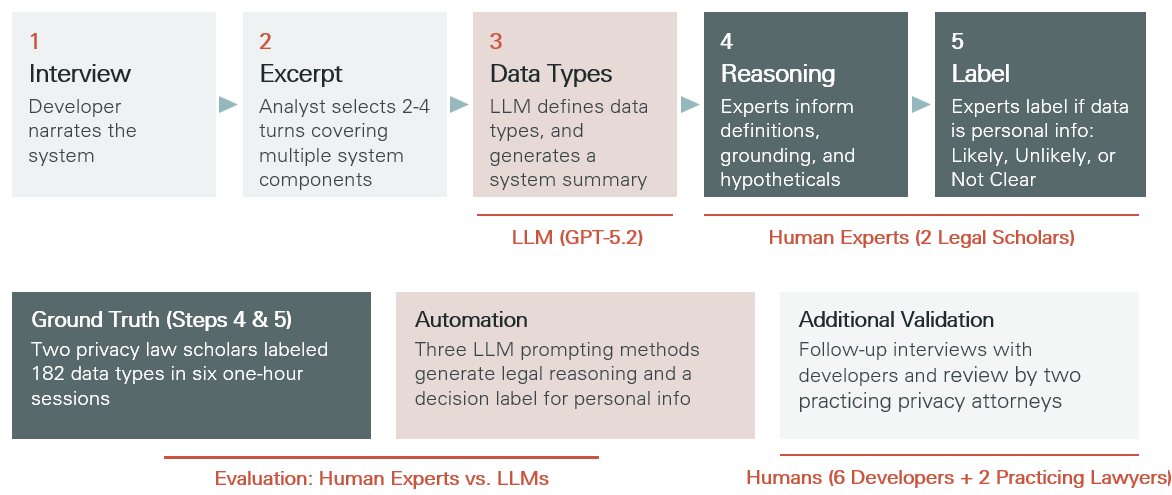}
    \caption{Approach Pipeline. \textnormal{In Step 1, we interviewed developers and asked them to describe their system. In Steps 2 and 3, we selected an excerpt from the interview and used GPT-5.2 to generate a summary of the system, as well as to extract all possible data types, regardless of whether they qualify as personal information. In Steps 4 and 5, we construct a ground truth dataset. This includes a reasoning trajectory that justifies why or why not a data type qualifies as personal information, and one label for whether the data type likely contains personal information, unlikely contains personal information, or is not clear given insufficient context. Then, we automate this process with three LLM-based pipelines, which we evaluate by comparing against our expert-labeled data. To validate cases where our legal experts say “Not Clear”, we also conducted follow-up interviews with developers, where we asked them to provide more technical facts that could help resolve the legal reasoning. We also reviewed the same task with two practicing privacy attorneys to confirm their reasoning processes are similar to the ones we constructed.}}
    \label{fig:approach-pipeline}
    \Description{A flow chart diagram presents the methodology used in the paper to collect and construct data.}
\end{figure*}

The remainder of the paper is organized as follows: in Section~\ref{section:related_work} we review related work; in Section\ref{section:approach} we describe our research method to discover the automated method to identify privacy signals; in Section\ref{section:evaluation} we describe our evaluation method; in Section~\ref{section:results} we report our evaluation findings, with our discussion in Section~\ref{section:discussion}, threats to validity in Section~\ref{section:threats} and conclusion in Section~\ref{section:conclusion}.

\section{Background and Related Work}
\label{section:related_work}

This section reviews prior work relevant to detecting privacy signals in developer narration. 

\subsection{Privacy Signals and Privacy Smells}

In this paper, a privacy signal is an indicator, inferred from developer narration,  that a software operation may collect, process, store, or disclose personal information, as defined by California law. A privacy signal does not by itself establish that the operation threatens privacy or violates a legal requirement, but instead identifies candidates for further PIA evaluation and assessment of the nature of the data processing, associated privacy risks, and presence of appropriate safeguards. In contrast, privacy smells~\cite{KSB20} are narrower indicators of a ``system's non-compliance with privacy design strategies,'' and thus suggest potential defects in the system's privacy-related design. A privacy signal is therefore an input to further assessment, rather than a finding of a privacy risk or design defect in itself. Huang et al. (2023) describe a method based on fine-tuned Bidirectional Encoder Representations from Transformers (BERT) and Conditional Random Fields models to identify personal information types in user-authored scenarios, which yielded a weighted precision of 0.70 and recall of 0.72~\cite{HKH+23}. The work by Huang et al. illustrates a privacy signal, as the scenarios were authored to describe routine system activities and the personal information was subsequently inferred without explicit indication of threat or protection by the system.
 
\subsection{Privacy Impact Assessments and Consultation}

Prior work has focused primarily on privacy risk assessment and threat modeling, while ignoring the consultation phase of PIAs~\cite{WIF+24}. A sound basis for consultations is the software design review, which is typically conducted among members of a software development team and serves to identify errors in software design, which may include inconsistencies or unworkable design, inefficiencies that create barriers to construction, ambiguities that include unclear interpretations and inflexibilities where design does not accommodate change~\cite{PW87}. In addition, checklists have been used to guide design reviewers in the software inspection process and are ideally composed of questions that can be written on a single page~\cite{Bry99}. Unlike software design reviews, the PIA consultation is narrowly focused on what data is collected, how it is processed, stored and purged in the system, and for what purposes the data is used~\cite{FSM+21, PH17}. Internally, organizations rely on informal data mappings among personal information types, software systems and components and, despite calls for architectural models of privacy~\cite{SC09}, responses have been notional and visionary without formal or experimental evaluation. 

\subsection{Architecture and Data Flow Modeling}

Unlike code, software architecture provides a high-level, comprehensive view of data processing across systems. In architecture, privacy is a quality attribute like security, performance and usability~\cite{KX23}, and architectural views can be used to annotate architectural elements with data processing purposes, data subject types and personal information types for PIAs~\cite{SDV+19, KX23}. Sion et al. (2019) argue that LINDDUN – a popular privacy threat modeling technique~\cite{DWS+11} – can be used to analyze such views for privacy risks, because LINDDUN is designed to analyse data flow diagrams (DFDs)~\cite{SDV+19}. Seifermann (2016) proposes extending the Palladio Component Model (PCM)~\cite{Sei16}, an architectural description language (ADL), to support data flow analysis using discrete event simulation~\cite{BKR09}, and Hahner et al. (2021) propose using Prolog to check confidentiality constraints over data flows for satisfiability~\cite{HSH+21}. Related to ADLs, Ahmadian et al. (2018) proposes using the Unified Modeling Language (UML) to conduct PIAs~\cite{ASR+18}, which can be extended by formal notations for analysis~\cite{SB06}. Notably, DFDs can be expressed in high-level terms of business goals, or low-level terms of software operations, while certain privacy matters, such as consent verification~\cite{RBP+23}, require tracing data flows through low-level operations~\cite{AS+21}. 

In data flow modeling, Herwanto et al. (2022) generate partial DFDs from user stories, which broadly describe a user interaction with a system but lack low-level detail on software operations~\cite{HQT22}. Huang et al. (2023) extracted data types from user-authored scenarios, which include richer detail about user-facing interactions with software, and they demonstrated how to collect privacy risk ratings from users using real-time scenario analysis~\cite{HKH+23}. Breaux et al. show how to manually formalize data flow models expressed in privacy policies using Description Logic~\cite{BHR14} and how to automatically check these models for privacy principle violations~\cite{BSH15}. Robol et al. (2023) further show how these data flow models can be used to verify user consent before data processing in large-scale systems, even when users are dynamically granting and revoking their consent in real-time and while privacy policies are simultaneously changing~\cite{RBP+23}.

\subsection{Legal Reasoning and the Determination of Personal Information}

While prior work described above models how personal information moves through systems, detecting a privacy signal requires determining whether the data involved in a software operation constitutes personal information under a relevant legal framework. This determination requires applying a legal definition to a technical \textit{fact pattern}, which is a set of facts to which a legal rule or standard is applied and is necessarily an exercise in legal reasoning.

A major challenge with computational approaches to legal reasoning has historically been that most legal reasoning does not resemble conrete ``if-then'' relationships. General legal terms often exhibit an open texture (e.g. the ``reasonable person standard'', ``substantial similarity'', ``unconscionable'' etc.), consisting of a core of relatively clear applications surrounded by a penumbra of cases in which their applicability is uncertain~\cite{Har94,Har58,Sch08,SAG+23a}. The CCPA definition of ``personal information'' exhibits this structure. The statute defines personal information as information that ``identifies, relates to, describes, is reasonably capable of being associated with, or could reasonably be linked, directly or indirectly, with a particular consumer or household''~\cite{CCPA}. Enumerated examples, such as a consumer's ``real name'' (\S 1798.140(v)(1)(A)), provide relatively straightforward instances. The general standards, by contrast, require a judgment about when a connection between information and a consumer or household is ``reasonable.'' Applying these standards to particular data types may require consideration of statutory context, legislative purpose, judicial precedent, implementing regulations~\cite{CCPARegs}, and regulatory guidance that the definition itself does not supply. Vagueness of this kind is a feature of legal language, as no drafter can anticipate every circumstance in which a definition will be applied~\cite{End00,Sch08}.

This sort of legal reasoning through novel fact patterns is a cornerstone of first year legal education. In the classic Issue--Rule--Application--Conclusion (IRAC) method, lawyers must first identify the legal question (e.g. ``does storing a customer's name alongside their address in a delivery app constitute storing personal information?''). Second, they identify a rule that is abstracted from a similar case and applied to the new one in front of them~\cite{Lev49}. Third, they apply the rule by matching facts of the case to various elements of the rule to determine if they fit~\cite{Sun93}. For example, by its plain language CCPA's language defines personal information as information that is ``reasonable capable of being associated with...a particular consumer.'' By its plain language, ``reasonable'' does not tell a developer much about how the rule applies to a specific data type (e.g. addresses in a delivery app), but a lawyer would understand the rich context around how courts have defined reasonableness in areas such as torts or consumer law. Fourth, the lawyer would state the conclusion, with the understanding that a conclusion could be revised as new evidence or arguments emerge~\cite{PS15}. In our context, a lawyer might think that a particular data type constitutes personal information given the facts as she understands them, but a developer may clarify some facts in a way that changes the analysis and therefore the ultimate conclusion.    

Beyond this formal structure, reasoning in legal practice is also shaped by human interactions between lawyers and clients, and how each party interprets the other. For example, a lawyer may be more risk averse when representing someone in litigation than when informally advising a friend about a legal problem with their landlord. Attorneys are also often tasked with advising clients how to navigate novel situations for which there is no clear existing precedent. Wendel's account of legal advising, for example, contrasts approaches that treat legal permissibility largely as a function of what existing law clearly prohibits (e.g. running a red light) with a legal-process approach requiring lawyers to interpret law in good faith by reference to the reasons, purposes, and values underlying legal rules (e.g. determining how a privacy law applies to a brand new technology)~\cite{Wen19}. In a PIA, the attorney's task may therefore include not only reaching a conclusion about the applicability of a legal definition but also identifying unresolved questions and communicating the conditions under which that conclusion would change. Though we do not claim that a language model adopts such postures in any substantive sense, the distinction is suggestive: a prompt that directs the model to consider how a regulator would view a data type frames the task differently than one that directs it to enumerate all reasonable interpretations of a data type, and these framings can yield different reasoning trajectories.

The formal representation of legal reasoning has been a longstanding subject of AI-and-law research. Ashley's work on case-based reasoning, for example, represents legal argument as the identification of relevant similarities and differences between a new fact situation and prior cases, and the use of hypotheticals to test competing characterizations~\cite{Ash90,Ash17,Ash19,PS15}. Recent empirical work asks whether large language models can perform this interpretive labor~\cite{SAG+23b,GAG+23,BHV23}, and findings reveal that the difficulty lies precisely at the boundary of competing hypotheticals. Blair-Stanek and Van Durme show that leading models return unstable answers to hard legal questions, reaching opposite conclusions on identical inputs even at temperature zero~\cite{BV26}. Related work further shows that outputs can be highly sensitive to prompt formulation~\cite{SAG+23b,WSW+25} and that models frequently fail to abstain when no adequate basis exists, producing a confident classification where the correct response is to withhold one~\cite{ZGS+25}.

Drawing on this literature, we represent legal reasoning as a trajectory that connects a data type and its technical context to a legal classification through the identification of relevant facts, consideration of alternative fact patterns, and application of the legal definition. In addition to supporting a classification, such a trajectory can expose assumptions and gaps in technical knowledge that warrant further consultation with developers. We evaluate this approach using the CCPA definition of personal information.

\section{Terminology}
This paper relies on the following legal and technical terms.

\textbf{Data Flow}: The transfer of data between users, system processes, storage devices and entities external to the system. This includes data flow across interfaces, including user interfaces, service endpoints and functions calls.

\textbf{Data Types}: The category of information stored in a computer system or on a network. Unlike primitive data types, e.g., Boolean, integer or strings, in this paper data types refers to an abstract information type that may be represented by a single primitive or a composition of primitives which are stored in files, databases or transmitted over networks.

\textbf{Design Narration}: Spoken descriptions of how a computer system is designed, including what kind of data types are collected, stored, processed, and transferred by the system. This narration may cover algorithmic design, including descriptions of functions, methods or procedures in source code, and architectural design, including services, frameworks and components. Design narration often situates design in the larger environmental context in which computer systems operate, which covers the goals that stakeholders aim to achieve using the system.

\textbf{Fact Pattern}: The set of facts to which a legal rule or standard is applied. A \textit{technical fact pattern} describes a software system: the data it processes and the context in which that data is collected, used, stored, or disclosed. In this study, the technical fact pattern for a data type consists of the system summary, the data type name and definition, and the narration excerpt.

\textbf{Hypothetical}: An alternative fact pattern posited to test how a legal standard applies when a legally material fact differs. A hypothetical marks a fact that the narration leaves open and that can be confirmed with the developer. The design alternatives discussed in Section IV, by both the experts and the prompting methods, are hypotheticals about system design.

\textbf{Legally Material Fact}: A fact whose presence, absence, or characterization could change how a legal standard applies, and therefore the conclusion.

\textbf{Personal Information}: Under the CCPA, information that ``identifies, relates to, describes, is reasonably capable of being associated with, or could reasonably be linked, directly or indirectly, with a particular consumer or household'' (\S 1798.140(v)(1)). A \textit{consumer} is any natural person who is a California resident, including a business's employees and contractors (\S 1798.140(i)). The definition excludes publicly available information, deidentified information, and \textit{aggregate consumer information}, meaning information that relates to a group or category of consumers, from which individual identities have been removed, and that is not linked or reasonably linkable to any consumer or household (\S 1798.140(b), (v)(2)--(3)).

\section{Approach}
\label{section:approach}

In practice, the PIA threshold assessment is conducted prior to a consultation phase and is intended to detect early privacy signals~\cite{FSM+21,PH17}. Questionnaires implemented using surveys require developers to synthesize their knowledge of software operations into discrete answers, which can miss or overlook important privacy signals because the developer misunderstands a legal definition or they fail to recall relevant details of the operations without the additional context created by narrating design. In addition, questionnaires must anticipate how to elicit privacy signals across a diverse and extensive range of software operations. In contrast, the method envisioned herein relies on developer narration for a few reasons:

\begin{itemize}
    \item We assume that, in most cases, speech requires relatively less effort to produce than completing written surveys;
    \item During an interview, the developer can cover wide spans of the system's architecture and operations while also diving deep into low-level technical details of specific components or functions; and
    \item An interviewer can direct the speaker to focus on particular aspects of the system, particularly if the interviewer has knowledge of potential ``hotspots'' from observing regulatory enforcement actions;
\end{itemize}
Furthermore, speech overcomes many limitations that exist in analyzing software artifacts such as architectural diagrams or source code, which includes the artifact's relative narrowness and staleness over time. Due to the relatively low cost of generating and recording speech, if aspects of the system change, the developer can update their narration with relative ease.

In the remainder of this section, we introduce: (1) background on large language models relevant to our approach; (2) a developer narration study, in which we elicited design narration from software developers independent of privacy concerns; (3) a process for capturing design context from narration, including legal reasoning trajectories aimed at detecting privacy signals; (4) the method for follow-up interviews with developers to evaluate technical veracity of detected signals; and (5) interviews with privacy attorneys to evaluate the legal utility of the detected signals.

\subsection{Background on Language Models}

We used the Together API with \textit{Llama-4-Maverick-17B-128E-Instruct-FP8} model and OpenAI API with \textit{gpt-5.1-2025-11-13} model with $temperature = 1.0$. We chose LLaMA 4 Maverick 17B-128E, because it is a multimodal language model natively pre-trained on data in multiple modalities, including text, code, audio and imagery, in addition to being a Mixture-of-Experts (MoE) model, which reduces inference cost as the model architecture performs inference using only a subset of parameters in each layer, allowing a router layer to choose the combination of experts~\cite{}. In contrast, GPT-5.1 is a large reasoning model fine-tuned to generate long chain-of-thought (CoT) before responding. While CoT prompting has improved accuracy across multiple NLP benchmarks~\cite{KGR+22,WWS+22}, zero-shot and few-shot CoT prompting can result in unfaithful reasoning due to missing reasoning steps~\cite{TMP+23} and due to unidirectional reasoning trajectories~\cite{QLY+23}. Multiple improvements have been proposed, including self-ask~\cite{PZM+23} to identify intermediate reasoning steps needed to answer compositional questions, plan-and-solve~\cite{WXL+23} and step-back~\cite{ZMC+23} prompting to identify reasoning objectives before generating trajectories, and tree-of-thoughts~\cite{YYZ+23} to introduce backtracking. Subsequently, techniques to train LLMs to natively generate CoT have been introduced~\cite{ZWM+24} and evidence shows that reasoning models produce reasoning behaviors unlike non-reasoning models~\cite{GCS+25}. Therefore, we experiment using both non-native (LLaMA 4) and native (GPT-5) reasoning models.

\subsection{Interviews with Software Developers}
Developer narration was obtained by conducting 10 interviews with 9 software developers enrolled in a graduate (8) or undergraduate (1) degree in software engineering, mechanical engineering, or information technology through an accredited program based in the United States. The research protocol to interview human subjects was reviewed, approved and monitored by an Institutional Review Board (IRB). Prior to enrollment, all participants had obtained at least one year of industrial software engineering experience, averaging five years of experience across all participants.

The interviewer was instructed to focus on data flows between parts of the system to understand both the source and destination of data flow and to not raise privacy as a topic, unless the participant raised the topic. Following is an example developer narration excerpt describing a medicinal delivery project:

\begin{quote}
\textbf{Interviewer}: And actually, I'll kick you off with some specific questions. Could you describe the purpose of your software system in plain terms, and why it's needed?

\textbf{Developer}: I think, I think the reason that the software system is needed is because of, like, to create, like, an end-to-end application, which can be used by people in the city. So it is more of an app which helps for, like, for delivery drivers. For example, in the city, if if you want to, if you want to send medicines from one place to another place. The problem that happens is it takes, like, 30 to 40 minutes for, like. Because‚ because I think the labor cost is higher. We have to consider those things. But that is the reason, like, the app, what it does is it, it creates a platform where a driver, like, is connected with, like, orders which are near to him, so that he can deliver those orders within, like, 15 minutes, like, around 10 to 15 minutes, and not, like, 40 minutes. So that was the purpose of that.
\end{quote}

The first author, who conducted the interviews, selected excerpts that spanned two to four speech turns and covered multiple system components while also crossing at least one system boundary, e.g., by interacting with a user or with an external system. The selected excerpts were next used to extract data types.

\subsection{System Summaries, Data Types and Definitions}
\label{section:data_types_and_definitions}
In addition to a design narration excerpt, the privacy signals detection framework depends on: (a) brief system summary to establish the purpose and overall context of data processing; (b) a data type name; and (c) a definition of the data type grounded in the system summary. To that end, we employed a large language model (\texttt{gpt-5.2}) to generate the summaries, data types and data type definitions, which we now discuss.

The system summaries were generated from the transcript excerpts. In practice, the summary could be obtained by requesting that the developer briefly summarize their system a few sentences, or they could be generated during an interview over the course of a developer's design narration. The zero-shot LLM prompt using a minimal template $T(v_e)$ consisting of a one-sentence introduction (an agent role), task instruction, output format, and the narration excerpt $v_e$ appears in Appendix~\ref{appendix:prompt0}.

Next, we generated a list of data types from each selected narration excerpt, regardless of whether the data type is or contains personal information. The minimal prompt template $T(v_e)$ for data type extraction appears in Appendix~\ref{appendix:prompt1}.

We evaluate the data type extractor by first labeling the original excerpt to identify data types. The first author, who conducted the interviews, next labeled the excerpts to identify data types in the narration that flow among system components. The author was instructed to label all data types without limitation to those affecting personal privacy. The evaluation consists of checking whether the ground truth traces match the extracted data type traces, wherein a trace consists of pair $(e_{i}, e_{j})$ for $0 \le i,j \le |E|$ for the sequence of characters in the excerpt $E$. Each data type can be traced to zero or more phrases in an excerpt. We calculate the precision and recall using the Jaccard distance between the extracted types and the ground truth types. If the Jaccard distance, calculated as $J(A,B) = |A \cap B| / |A \cup B|$, is greater than 0.30 for the ground truth traces A and extracted data type traces B when comparing two types, then the extracted type is a \textit{true positive}, otherwise the type is a \textit{false positive}. If a ground truth type has no matching extracted types, then that type is a \textit{false negative}. We compute the Jaccard distance over a ground truth type trace set $G=(g_{0}, .., g_{n})$ and extracted type trace set $X=(x_{0}, ..., x_{m})$ by computing the distance covered by all traces $D$ and only the overlapping distance $O$ as follows, where we subtract $O$ from $D$ because the overlap is counted twice in $D$:

\begin{equation}
D = \sum_{t \in (G \cup X)} t_{1} - t_{0}
\end{equation}
\begin{equation}
O = \sum_{g \in G} \sum_{x \in X} \max(0, \min(g_{1}, x_{1}) - \max(g_{0}, x_{0}))
\end{equation}
\begin{equation}
J(A,B) = O / (D-O)
\end{equation}

After extracting the data types, we next generated a definition for each data type grounded in the system summary using the prompt $P_{D} = I_{D}; T(v_s, v_t)$ using the system summary $v_s$ and data type $v_t$, which yields a definition $v_d$; the prompt appears in Appendix~\ref{appendix:prompt2}.

We chose to condition the generated definition upon the system summary to disambiguate the word sense, which can otherwise yield the wrong definition. For example, when conditioning the definition of ``standardized test file format'' on the system summary, the generated definition refers to the file format of a unit test, which is correct; whereas without the narration, the generated definition refers to the format of a standardized test, such as a survey or questionnaire. In the conditioned setting, ``standardized'' refers to the format, whereas in the unconditioned setting, ``standardized'' refers to the test. The definitions are evaluated by the second author during the construction of reasoning trajectories, which we now discuss.

\subsection{Reasoning Trajectory Ground Truth}
\label{subsection:reasoning-method}
Prior work consistently shows that manually constructed CoT meets or exceeds other prompting strategies, including plan-and-solve~\cite{WXL+23} and AutoCoT~\cite{ZZL+23}. For this reason, we created a ground truth dataset by manually labeling all data types extracted from the narration excerpts with reasoning trajectories that describe why the data type is or is not personal information. The trajectories were created during six meetings of the second author, who has over 15 years of software engineering research and teaching experience, and the third and fourth authors, who have over 10 years experience in privacy law research and teaching. The second author validated that generated data type definitions were correct and provided technical interpretation of the narration, while the third and fourth authors provided insight into how legislators, regulators, and the judiciary have weighed in on the interpretation of the legal definitions. In addition to the data type, data type definition, and excerpts, the meeting participants also had available the generated system summaries and the California Consumer Privacy Act (CCPA) Section 1798.140(v), which describes the legal definition of personal information. We refer to the second, third, and fourth authors as the ``experts,'' and reserve ``attorneys'' for the practicing attorneys described in Section~\ref{section:attorneys}.

During the meetings, the authors discussed the data type name, generated definition and speech excerpt with phrases from which the data types were extracted presented in bold. In addition to discussing the possible design alternatives behind the narration, the authors chose one label, conditioned on the data type name, generated definition and interview excerpt with bold highlights, to indicate whether the data type included personal information as follows: \textit{likely}, indicating that the data type likely includes personal information; \textit{unlikely}, indicating that the data type unlikely includes personal information; or \textit{not clear}, if the provided context was insufficient to choose either likely or unlikely. The meeting was conducted over six one-hour Zoom sessions that were audio recorded and transcribed, and the transcription was used to extract the reasoning trajectory data from the authors discussions. All three authors finally reviewed the trajectories for inaccuracy and incompleteness before final approval.

Below is a manually constructed reasoning trajectory in which we itemized each ``thought'' as a sentence: thoughts $th_{1\text{-}2}$ describe a \textit{definition} of ``orders near driver'' and thoughts $th_{3\text{-}4}$ provide \textit{grounding} in the speech excerpt, while thoughts $th_{5\text{-}7}$ introduce \textit{hypothetical reasoning}, which explicates the conditions under which the data type does or does not contain personal information. Finally, thoughts $th_{8\text{-}9}$ summarizes in a \textit{conclusion}. 

\begin{enumerate}
    \item[\textbf{$th_1$}] Orders near driver refer to customer medicine orders that would be picked up or delivered to a location that is near the driver's current location. 
    \item[\textbf{$th_2$}] Medicine orders would contain a patient name, medicine name, and medicine dosage, which are health information, and the customer's delivery address, which is contact information.
    \item[\textbf{$th_3$}] To complete a delivery to the address provided, however, the driver would not need access to the health information, unless the order had special delivery or handling instructions specific to the type of medicine. 
    \item[\textbf{$th_4$}] This location would be received from the driver's mobile device and updated in real-time. 
    \item[\textbf{$th_5$}] If the order locations refer to where the orders would be picked up, then the locations could describe a pharmacy or other medicine distributor that provides previously purchased medicines to the driver for delivery to a customer. 
    \item[\textbf{$th_6$}] The pharmacy location would not be personal information, because this describes a business. 
    \item[\textbf{$th_7$}] If the orders describe the locations where the medicines should be delivered, then the orders  could contain the customer's name, delivery address and phone number.
    \item[\textbf{$th_8$}] Therefore, to find the orders near driver, the system must have access to the driver's location, which is geolocation data and thus personal information. 
    \item[\textbf{$th_9$}] In addition, the orders themselves would contain personal health and contact information.
\end{enumerate}

\subsection{Zero-Shot Reasoning Trajectories}
The first method consists of \textit{direct-prompting} to generate reasoning trajectories in a single step from the extracted data types. A \textit{reasoning trajectory} consists of a series of tokens $(t_{0}, t_{1}, ..., t_{n})$ that represent a chain-of-thought (CoT) process~\cite{KGR+22,WWS+22}. Trajectories can also be expressed as ``thoughts'' or steps by assuming that CoT is generated with each thought or step on a newline or in a separate sentence.

Zero-shot CoT using the ``Let's think step by step'' and similar phrases has shown improvements primarily in math and symbolic and algorithmic reasoning problems~\cite{SYR+25}. However, prompting strategies aimed at improving upon CoT performance repeatedly show that using manually constructed, few-shot examples outperforms zero-shot CoT~\cite{WXL+23,ZZL+23}. This may be because demonstrations are believed to mainly introduce a sample distribution of the input text and the overall format of the sequence to generate~\cite{MLH+22}. 

We designed the prompt using a minimal template to include a list of manually constructed demonstrations that show the expected shape the CoT output, expressed using a reasoning instruction $I_R$ that to induce CoT generation in the single-step prompt $P_{S} = I_{R}; D_{S}; T(v_d, v_e)$ for inputs data type $v_d$ and transcript excerpt $v_e$. The demonstrations $D_{S}$ consist of $k \ge 0$ demonstrations, which each use the same sub-template format as the task, including sections for \texttt{[DATA TYPE]}, \texttt{[EXCERPT]} and \texttt{[REASONING]}. In addition to instructing the model to generate a trajectory in less than 200 words, we further instruct a format for the reasoning to include a definition, grounding, alternatives, likelihood and conclusion (see Figure~\ref{fig:prompt3}). Whereas JSON output can be used to ease post-processing, we chose non-JSON output with headings to support increased fluency in reasoning trajectory generation and relied on regular expressions to extract data for evaluation.

\begin{figure}[htbp]
    \centering
    \begin{minipage}{0.85\linewidth}
        \begin{lstlisting}[basicstyle={\scriptsize\ttfamily}]
### Introduction
You are an expert in the definition of personal information as follows:
{legal_definition}

### Instruction
Read the following data type and an interview excerpt with a developer who is describing the context of how the data is used in their system. Respond by briefly reasoning in 200 words or less about the data type and the context of its use in a system that relate to whether the data is or is not personal information.

### Format
Definitions:
<text that defines the data type and relevant terms>

Grounding:
<text that grounds and relates the definitions in excerpt>

Alternatives:
<numbered list of design alternatives where the data type is or is not personal information>

Likelihoods:
<numbered list of labels indicating whether each design alternative is: Likely, if the alternative is likely to be true, given the grounding; Unlikely, if the alternative is unlikely to be true, given the grounding; Not Clear, if the grounding does mot provide sufficient context to decide.

Conclusion:
<a single label to indicate if the data type is personal information: Likely, Unlikely or Not Clear

### Task
[DATA TYPE]
{data_type}

[EXCERPT]
{interview_excerpt}

[REASONING]
        \end{lstlisting}
    \end{minipage}
    \caption{Single-shot Reasoning Prompt}
    \label{fig:prompt3}
\end{figure}

\subsection{Few-Shot Single-Step Reasoning}

The second method consists of few-show chain-of-thought (CoT) prompting, in which we sampled six human-authored reasoning trajectories from the ground truth data as few-shot demonstrations. To that end, we sampled the longest trajectories while balancing each of the decision labels (likely, unlikely and not clear) to yield six total demonstrations. The prompt $P_{F} = I_{F}; T(v_x, v_s, v_d, v_e)$ maps the text linearization of six demonstration $v_x$ using the sub-template $S(v_{si}, v_{di}, v_{ei}, v_{ri}, v_{li})$ for the demonstration summary $v_{si}$, definition $v_{di}$, excerpt $v_{ei}$, human-authored reasoning $v_{ri}$ and decision label $v_{li}$ for $0 < i \le 6$. The sub-template, which appears in Appendix~\ref{appendix:prompt-few-shot-sub}, is instantiated six times and concatenated to yield string $v_x$ used in the prompt template shown in Appendix~\ref{appendix:prompt-few-shot}.

\subsection{Multi-Step Decomposed Reasoning}
The third method consists of a decomposed prompting using multiple steps as follows: (1) generating a definition of the data type (see Section~\ref{section:data_types_and_definitions}); (2) grounding the provided legal definition $v_l$ in the data type, generated definition, and interview excerpt; (3) generating design alternatives from the data type, generated definition and grounding; and finally (4) estimating the likelihood of each design alternative. Given a model $M$, we generate the data type definition $v_f$, legal definition grounding $v_g$, set of design alternatives $[v_a]$, predicted likelihood for each alternative $v_p$ and the predicted conclusion $v_c$ indicating whether the data type is personal information via the four prompts, respectively:

\begin{enumerate}
\item $P_{D1} = I_{D1}; T(v_d, v_e)$, $M(P_{D1}) \rightarrow v_f$
\item $P_{D2} = I_{D2}; T(v_d, v_e, v_f, v_l)$, $M(P_{D2}) \rightarrow v_g$
\item $P_{D3} = I_{D3}; T(v_d, v_f, v_g)$, $M(P_{D3}) \rightarrow [v_a]$
\item $P_{D4} = I_{D4}; T(v_e, v_a)$ , $M(P_{D4}) \rightarrow v_p$
\item $P_{D5} = I_{D5}; T(v_d, v_f, v_g, v_a)$, $M(P_{D5}) \rightarrow v_c$
\end{enumerate}

The design rational for the decomposed prompt is based on two observations of the \textit{residual stream} introduced by Elhage et al. in which input vectors to the transformer are read and written to additively to yield a current set of vector values at each layer on the network~\cite{EOH+21}. Within each layer, there are specialized attention heads, called \textit{induction heads}, which perform copying and routing of residual information from previously seen token vectors into the current token vector values~\cite{OEN+22}, followed by a feed-forward network layer which operates as a kind of \textit{key-value store}, recalling information learned during the pre-training phase~\cite{GSB+21}.

These observations create two interleaving, dynamic processes: a \textit{synthesis process} based on the induction head behavior that recognizes patterns in the residual stream to peak the output distribution around the input tokens; and a \textit{recall process} informed by the feedforward layers that shape the residual stream around model weight-encoded knowledge that leads to an output distribution drawing more on statistical patterns learned during pre-training.

In the decomposed prompt, $P_{D1}$ and $P_{D3}$ are recall prompts that generate the data type definition and design alternatives primarily from model's pre-training, and $P_{D2}$ and $P_{D4}$ are synthesis prompts that first ground the legal definition in the unseen and synthesized technical context (data type name, generated definition and interview excerpt) and second classify the design alternatives using pre-defined likelihood labels. We use recall prompts to expand the input context into prospective technical descriptions and synthesis prompts to blend and shape the input context into a summary output.

While we present synthesis and recall as two seemingly opposing processes, they actually work in tandem. In $P_{D1}$, for example, we observed in early experiments that definitions generated without the developer narration could lead to an incorrect word sense. For example, generating the definition for ``standardized test file format'' without narration leads the word sense of ``test'' to be biased by the adjective ``standardized'' yielding a definition about surveys and questionnaires. Alternatively, including the narration leads ``standardized'' to bias the ``format'' yielding a definition about unit tests files. Thus, ``standardized test'' draws meaning from the model's pertaining (recall), whereas ``standardized test format'' draws meaning from the developer narration (synthesis).

Similarly, injecting the legal definition into prompt $P_{D3}$ yields design alternatives that closely follow the legal definition’s lexical variants, including alternatives that focus on the data anonymization and aggregation practices described in the definition (synthesis), ignoring the technical possibilities (recall). Alternatively, injecting the legal definition earlier into prompt $P_{D2}$ synthesizes scenarios grounded in the technical and legal context (data type, interview excerpt, and the legal definition). This grounding is later used in prompt $P_{D3}$ to recall design alternatives that fit the synthesized patterns of personal and non-personal information from the grounding.

\subsection{Follow-Up Interviews with Software Developers}
\label{subsection:approach-dev-validation}

Previously interviewed developers were re-invited to validate the data types and reasoning trajectories constructed using the privacy signals detection framework. Six developers accepted and participated in a follow-up interview to discuss data types from their software system. For each data type, the first author derived validation questions using the corresponding reasoning trajectory for that data type from Section~\ref{subsection:reasoning-method}. Each question served to validate one or more thoughts $th_n$ in the trajectory. Questions emphasized validating hypotheticals: where reasoning includes a condition keyword, e.g., ``if'' or ``when,'' these conditions were presented as verification questions. To do so, we asked developers to confirm or refute the conditions; if the condition was true, then the legal consequent of the thought was determined to be true. The author posed these questions to the developer in an audio-recorded interview. The interviews last approximately 45 minutes and cover 8-10 data types. 

In the interview, the developer was first presented with the legal definition of personal information under the CCPA, along with brief examples. Next, the interviewer introduced each data type along with the developer's original speech excerpt, marked up to indicate text spans responsive to the data type under consideration. For each data type, the interviewer then asked the prepared questions to validate legal reasoning. 

During the interview, the interviewer logged the revised legal decision conditioned on any new evidence provided by the developer. After the interview, the interviewer closely reviewed these revised decisions ("Likely", "Unlikely", or "Not Clear"). To complete the revised reasoning, the authors analyzed the developer's feedback with respect to the original legal reasoning, then deduced a final revised decision given the new developer information. The authors checked for logical entailment from the original legal reasoning trajectory and the additional technical facts provided by the developer. 

\subsection{Interviews with Privacy Attorneys}
\label{section:attorneys}

The legal reasoning used to construct the ground truth dataset was checked for consistency with the reasoning of practicing US privacy attorneys by interviewing two attorneys who advise clients on privacy and data protection law.
 
We selected 17 data types across eight software systems from the ground truth dataset to cover all three legal conclusion labels and a range of legal and technical complexity. The purposeful selection avoided similar or redundant data types and sampled types that cover personal attributes, data collected from a user and data processed by a backend service. We centered the attorney interviews using an \textit{interactive docket} in which data types were grouped by software system. For each system, the docket presented the system summary and the name and definition of each selected data type. For each data type, the docket contained the reasoning trajectories, which were hidden so that attorneys were unbiased by the reasoning. Both attorneys separately assessed the same five systems in the docket, comprising eight data types in total.
 
The interview procedure was as follows. First, attorneys were provided the CCPA definition of personal information. For each data type, we asked them to determine whether the data type constituted personal information, given its definition and the system summary; explain their reasoning; identify technical facts that could change their conclusion; and formulate the questions they would ask the developer to obtain those facts. The results were used to examine whether practicing attorneys identify similar legally material facts, considered similar hypotheticals, and recognized similar gaps in the available technical information as the authors who constructed the ground truth trajectories.
 

\section{Evaluation}
\label{section:evaluation}

The methods are evaluated using the ground truth dataset and metrics designed to evaluate the impact of privacy signals on discovering privacy concerns that require follow-up assessment. The metrics are calculated over the label domain Likely (L), Unlikely (U) and Not Clear (N) used to indicate whether a data type is personal information. The labels are recorded during each experiment in label pairs $(e_{i}, m_{i})$, consisting of an expert label $e_i$ and model predicted label $m_i$ for $0 < i \le n$ and data type $i$ drawn from $n$ data types extracted from a developer narration. The following metrics are reported over the label pairs:

\begin{itemize}
    \item \textbf{Agreement} measures the frequency of model-generated labels that match ground truth labels assigned by the experts, calculated by $\frac{1}{n} \sum e_{i} = m_{i}$
    \item \textbf{High-risk Disagreement} measures the frequency where the model predicts Unlikely, when the expert labels Likely or Not Clear, calculated by $\frac{1}{n} \sum e_{i} = U \land m_{i} \in \{L, N\})$
    \item \textbf{Follow-up} measures where the model predicts Not Clear, which requires a follow-up question to the developer to clarify the true label, calculated by $\frac{1}{n} \sum m_{i} = U$
    \item \textbf{Excess Follow-up} measures ratio of where the model predicts Not Clear, when the expert labels Likely or Unlikely, to the total number of model-predictions of Not Clear, calculated by $\frac{\sum m_{i}=N \land e_{i} \in \{L,U\}}{\sum m_{i} = N}$
    \item \textbf{False Positive} measures the frequency where the model predicts Likely, when the expert labels Unlikely, calculated by $\frac{1}{n} \sum m_{i}=L \land e_{i}=U$
    \item \textbf{False Negatives}  measures the frequency where the model predicts Unlikely, when the expert labels Likely, calculated by $\frac{1}{n} \sum m_{i}=U \land e_{i}=L$
    \item \textbf{Over-confidence} measures the frequency where the model predicts Likely or Unlikely, when the expert labels Not Clear, calculated by $\frac{1}{n} \sum m_{i}\in\{L,U\} \land e_{i}=N)$
\end{itemize}

The metrics measure the downstream implications of model-based privacy signal detection. We chose a conservative interpretation of ``high-risk'' disagreements, where the model misses the privacy signal, labeled as Likely by the expert, to include cases where the expert was uncertain. If the model-predicted label is Not Clear, then the user needs to ask follow-up questions to the developer to clarify their interpretation. Excess follow-up questions, which are those where the expert determines the data type is likely or unlikely personal information, costs developer time when developer engagement could be spent on the true signal. Similarly, the number of false positives indicate when the model misidentifies a positive signal, when the expert observed no signal, and inversely the number of false negatives when the model misidentifies the absences of a signal, when the expert observed a signal. Lastly, we report how often the model appears over-confident by predicting a clear presence or absence of the signal, when the expert was uncertain. In addition to chance-uncorrected Agreement, we also report Cohen's Kappa~\cite{Coh60}, which measures the degree of agreement above chance alone. Finally, we report the average token usage, cost and time for each method based on published service rates at the time of prompting.

\section{Experimental Results}
\label{section:results}

The evaluation results appear in Table~\ref{table:overall_results}, including zero-shot chain-of-thought (CoT) with medium (r=M) and high (r=H) reasoning, few-shot CoT with $k=6$ demonstrations, and the decomposed prompting method. The best measures are shown in bold. While no method outperforms any other with regard to all metrics, there are clear trade-offs observed in the results. Expert agreement is similar across each method with zero-shot exhibiting the highest Kappa at 49.1\%. All methods exhibited moderate Kappa agreement (40-60)~\cite{LK77}. Zero-shot prompting (r=M) shows the smallest high-risk (4.9\%), most follow-up (20.5\%), lowest false negatives (0.0\%), near lowest over-confidence (22.5\%). While zero-shot (r=M/r=H) shows the lowest average token usage (2237/2410), it also relies on large reasoning model (GPT-5.5) that generate costly reasoning tokens using more inference time, which accounts for the higher average cost (\$0.275) and longer average response times (9.292 secs). Few-shot prompting shows the largest high risk disagreement (14.8\%), fewest follow-ups (4.0\%), fewest false positives (2.8\%), highest over-confidence (29.0\%) and lowest average response time (3.328 secs). Finally, the decomposed method shows middling scores across most metrics with the lowest average cost (\$0.013) and highest average response time (8.085 secs).

\begin{table*}[htb]
    \caption{Overall Results Comparing Each Prompting Method}
    \label{table:overall_results}
    \centering
    \begin{tabular}{lcccccccccc}
    \toprule
& Agree $\uparrow$  & Kappa $\uparrow$ & H.Risk $\downarrow$  & Fol'up $\downarrow$ & False P $\downarrow$ & False N $\downarrow$ & Ovr'Cnf $\downarrow$ & Tokens & Cost $\downarrow$ & Time (s)$\downarrow$ \\
    \midrule
Zero-shot CoT (r=M) & 61.0 & 41.5 & \textbf{4.9} & 20.9 & 4.9 & \textbf{0.0} & 22.5 & 2237 & \$0.0223 & 6.792\\
Zero-shot CoT (r=H) & \textbf{66.5} & \textbf{49.1} & 5.5 & 14.3 & 7.1 & \textbf{0.0} & \textbf{22.0} & 2410 & \$0.0275 & 9.292\\
Few-shot CoT (k=6) & 64.8 & 43.1 & 14.8 & \textbf{4.0} & \textbf{2.8} & 2.3 & 29.0 & 9914 & \$0.0211 & \textbf{3.328} \\
Decomposed & 62.1 & 41.9 & 8.8 & 8.8 & 6.6 & 1.6 & 26.4 & 4610 & \textbf{\$0.0134} & 8.085\\
\bottomrule
    \end{tabular}\par
  \smallskip
  \begin{minipage}{\linewidth}
    \small\raggedright
    On agreement metrics alone, no method strongly outperforms others. Performance gains appear with zero-shot prompting for high-risk decisions and with few-shot prompting for follow-up decisions. Agreement is the percentage of decisions where the LLM-generated label matches the human legal expert. Cohen's Kappa adjusts agreement for matches that occur purely by chance. All methods achieve Kappa values between 0.41 and 0.49, which is widely accepted as moderate agreement. High-risk decisions occur when the LLM chooses "Unlikely" but the human expert chooses "Likely" or "Not Clear". Follow-up decisions arise when the LLM chooses "Not Clear", thus requiring follow-up discussions with a developer to acquire additional context.
  \end{minipage}
\end{table*}

The confusion matrices for zero-shot (r=H), few-shot and decomposed prompting are shown in Table~\ref{table:conf_zeroshot}, Table~\ref{table:conf_fewshot} and Table~\ref{table:conf_decomposed}, respectively. Overall, the confusion matrices show the relative degree of conservativeness in decisions: the zero-shot, high-reasoning method is the most conservative, showing the highest number of Not Clear decisions leading to the higher number of follow-ups reported in Table~\ref{table:overall_results}, followed by decomposed prompting and ending with few-shot prompting which is the least conservative method. The shaded cells indicate the model-predicted labels corresponding to high-risk disagreements led by few-shot and followed by decomposed and zero-shot (r=H).

\begin{table}[t]
    \caption{Zero-Shot CoT Prompting}
    \label{table:conf_zeroshot}
    \centering
    \begin{tabular}{c cccc|c}
        \toprule
        & \multicolumn{1}{c}{} & \multicolumn{4}{c}{Language Model - GPT-5.5 (r=H)} \\
        & & Likely & Unlikely & Not Clear & Total \\
        \cmidrule(l){2-6}
        \multirow{4}{*}{\rotatebox[origin=c]{90}{\small Human Expert}}
        & Likely   & 33 & \cellcolor{gray!30} 0  & 1  & 34 \\
        & Unlikely & 13 & 70                     & 7  & 90 \\
        & Not Clear  & 30 & \cellcolor{gray!30} 10 & 18 & 58 \\
        \cmidrule(l){2-6}
        & Total    & 76 & 80                     & 26 & 182 \\
        \bottomrule
    \end{tabular}\par
  \smallskip
  \begin{minipage}{\linewidth}
    \small\raggedright
    The rows represent labels assigned by a human legal expert. The columns indicate labels predicted by GPT-5.5 with high reasoning effort (r=H) and a single prompt without demonstrations. The shaded cells indicate model-predicted labels corresponding to high-risk disagreements.
  \end{minipage}
\end{table}

\begin{table}[t]
    \caption{Few-Shot CoT Prompting} 
    \label{table:conf_fewshot}
    \centering
    \begin{tabular}{c cccc|c}
        \toprule
        & \multicolumn{1}{c}{} & \multicolumn{4}{c}{Language Model - GPT-4.1} \\
        & & Likely & Unlikely & Not Clear & Total \\
        \cmidrule(l){2-6}
        \multirow{4}{*}{\rotatebox[origin=c]{90}{\small Human Expert}}
        & Likely & 28 & \cellcolor{gray!30} 4 & 0 & 32 \\
        & Unlikely & 5 & 81 & 2 & 88 \\
        & Not Clear & 29 & \cellcolor{gray!30} 22 & 5 & 56 \\
        \cmidrule(l){2-6}
        & Total & 62 & 107 & 7 & 176 \\
\bottomrule
    \end{tabular}\par
  \smallskip
  \begin{minipage}{\linewidth}
    \small\raggedright
    The rows represent decisions by a human legal expert. The columns indicate decisions by GPT-4.1 with few-shot demonstrations, where six expert reasoning trajectories were included in the prompt. The shaded cells indicate model-predicted labels corresponding to high-risk disagreements.
    \end{minipage}
\end{table}
    
\begin{table}[ht!]
    \caption{Decomposed Prompting}
    \label{table:conf_decomposed}
    \centering
    \begin{tabular}{c cccc|c}
        \toprule
        & \multicolumn{1}{c}{} & \multicolumn{4}{c}{Language Model - GPT-4.1} \\
        & & Likely & Unlikely & Not Clear & Total \\
        \cmidrule(l){2-6}
        \multirow{4}{*}{\rotatebox[origin=c]{90}{\small Human Expert}}
        & Likely & 31 & \cellcolor{gray!30} 3 & 0 & 34 \\
        & Unlikely & 12 & 72 & 6 & 90 \\
        & Not Clear & 35 & \cellcolor{gray!30} 13 & 10 & 58 \\
        \cmidrule(l){2-6}
        & Total & 78 & 88 & 16 & 182 \\
        \bottomrule
    \end{tabular}\par
  \smallskip
  \begin{minipage}{\linewidth}
    \small\raggedright
     The rows represent decisions by a human legal expert. The columns indicate decisions by GPT-4.1 with the decomposed prompting method. The shaded cells indicate model-predicted labels corresponding to high-risk disagreements.
     \end{minipage}
\end{table}

In Table~\ref{table:conf_developers}, we present results for validating legal reasoning trajectories by incorporating developer feedback. The rows of the table represent the original decision from the expert reasoning trajectory for 65 data types. These original decisions are compared against the columns, which show the revised decision after incorporating developer validation with the legal reasoning. On the diagonal, the decisions remain unchanged for about half of the items: 32 of 65 data types. On the off-diagonals, which represent revised decisions, 25 of the 33 revisions sit on the bottom row, where the legal experts chose ``Not Clear", and the developer evidence moves the label to ``Likely" or ``Unlikely". Of the remaining eight revisions, there is one item flagged as ``Likely" by legal experts, and the developer validation shifts it to ``Unlikely". The final seven revisions are flagged as ``Unlikely" by legal experts. Two of those seven are critical cases where developer validation shifts the decision to ``Likely", which we discuss in Section~\ref{section:discussion}. The last five revision items are shifted from ``Unlikely" to ``Not Clear" when developer feedback is incorporated.

In Table~\ref{table:conf_dev_llm}, we compare developer feedback against LLM-generated decisions for addressing uncertainty by legal experts. We identify 18 cases where legal experts chose ``Not Clear" and developer feedback is available for comparison against LLM-generated labels. In these unclear cases, the developer feedback and LLM zero-shot labels provide a second opinion for which side, ``Likely" or ``Unlikely", the data type qualifies as. Table~\ref{table:conf_dev_llm} illustrates differences in how developer validation versus LLM zero-shot labels responds to expert-labeled uncertainty. For 11 data types out of the 18 total, developer validation yields "Unlikely", whereas the LLM predicts "Likely" for 10 of these. They agree with "Not Clear" for six data types, matching the original legal expert decisions. 

\section{Discussion}
\label{section:discussion}

Developer feedback leads to critical revisions in legal reasoning. Table~\ref{table:conf_developers} shows two key scenarios where the original legal expert decision was ``Unlikely", but the developer validation shifts the revised conclusion to ``Likely".  In the first scenario, the data type in question is an \textit{LLM prompt for resume optimization or revision}, which is used for an AI-powered resume optimizer platform. The legal experts decide this data is unlikely to contain personal information, since it is likely a generic system prompt set by  developers. However, their legal reasoning trajectory shows an incomplete understanding of technical facts. Namely, the legal experts do not consider the use of string formatting to dynamically inject content into a string template. The developer addresses this during a follow-up validation interview, explaining how the system prompt will combine a user's resume into the prompt template.  As a result, the final prompt sent to the LLM for optimizing a resume will contain personal information from the user's resume, shifting the decision to ``Likely". 

In the second scenario, the data type under consideration is \textit{histogram data}, which the legal experts classify as aggregate data and thus ``Unlikely" to contain personal information. In their reasoning, the experts also acknowledge the possibility that ``if the histograms describe behavioral data for a person, then they are personal information." However, their final conclusion cites that it is more likely aggregate data. In contrast, the developer explains, ``The histograms do both, individual and aggregate; they represent the number of orders on an aggregate level, what items top selling, x-axis represents delivery type;  these are plots that are created from individual orders, each individual order has its own delivery time value then the histogram categorizes those values into ranges then counts how many orders fall into that range." He speaks to both hypotheticals in the legal reasoning, citing the use of both aggregate and personal information for histograms. Moreover, the developer highlights a different concept boundary for histogram data, where his understanding includes the input, which comprises personal information from individual orders. In contrast, the legal experts' boundary for histogram data focuses solely on the output, the actual aggregated counts displayed in the histogram.  

Besides correcting legal decisions, developer validation also helps resolve uncertainty in the penumbra of cases where it is genuinely unclear whether the CCPA definition of personal information applies~\cite{Har94,Har58,Sch08,SAG+23a}. In Table~\ref{table:conf_developers},  25 of the 31 cases marked as ``Not Clear" were resolved with developer evidence. The developers provided context that entailed a decision of either ``Likely" (12 cases) or ``Unlikely" (13 cases). To better understand how developers support legal reasoning under uncertainty, we will step through several examples.

Developers resolve legal uncertainty by clarifying the technical conditions that are pertinent for legal reasoning. Before follow-up consultations with developers, the technical fact pattern is often incomplete and insufficient to make a legal conclusion. For example, consider the scenario about a business system built to monitor online actions for product design. This system uses ``audit-related metadata for API requests" to monitor user actions. When presented with this data type, its definition, and its narration context, the legal experts highlight insufficient technical information about how the system operates: ``It is unclear what data is stored for auditing, thus it is unclear if the audit-related metadata includes personal information, such as identifiers of customer who generate these requests." This lack of information was presented to the developer, who provided additional descriptive context about the technical properties of the metadata used in his system: ``Yeah, I mean, it contains their IP address, and through the IP address. We were geolocating them, yeah, I mean, I'm not How that gets classified, but yes. Okay, we would capture those two things." This added technical fact confirms that the audit-related metadata does include personal information, resolving a key uncertainty in the legal reasoning.

In many examples, the insufficient technical information is framed as a hypothetical. To demonstrate this pattern, we will examine a restaurant management platform that tracks customer orders. Within this system, we evaluate whether the \textit{order identifier} data type qualifies as personal information. The legal reasoning for this data type exhibits many cases of hypotheticals, which highlight a lack of technical information needed to make a legal conclusion: 
\begin{quote}
    \textbf{Expert Reasoning:} If the order identifier is a randomly generated or otherwise system-assigned string that identifies only an order, then it would not be personal information. However, if the identifier embeds or is associated with a customer's user ID, employee ID, account, or another personal identifier (for example, by appending the developer's ID to each agent they launch), then it could be linked to that person and would constitute personal information. Because the excerpt does not explain how the identifier is generated or whether it is linked to a customer or employee, it is unclear whether the unique order identifier is personal information.
\end{quote}
The hypotheticals here underscore a lack of understanding about how the order identifier is created, enumerating several possibilities such as ``randomly generated", ``system-assigned string", and ``embeds or is associated with a customer's user ID". The reasoning concludes with a statement of uncertainty, emphasizing that the available technical information ``does not explain how the identifier is generated or whether it is linked to a customer or employee." We use these hypothetical statements to derive validation questions for the developer, specifically to fill the gap about how order identifiers are generated. When presented with a question about how order identifiers are created, the developer responds with:
\begin{quote}
    \textbf{Developer:} So The order ID was created, to be, like, a unique identifier for every transaction in the system. And the way I thought about, like, creating this order ID was… I took some inspiration from Clinical research trials, and, like, how they… Create, like, unique identifiers for their patients. Like, for example, taking the first… Name and last name's initial, like letters. Then the last two digits of their birth here. And then combining all of that… Creating this unique identifier.
\end{quote}
This response introduces crucial technical facts and confirms that the order identifier embeds personal information such as birth date and initials from a person's first and last name. This additional information about the technical system clarifies the legal reasoning by addressing the specific lack of understanding necessary to make a conclusion.

\begin{table}[t]
    \caption{Legal Expert Decisions Qualified with Developer Feedback}
    \label{table:conf_developers}
    \centering
    \begin{tabular}{c cccc|c}
        \toprule
        & \multicolumn{1}{c}{} & \multicolumn{4}{c}{Developer Feedback} \\
        & & Likely & Unlikely & Not Clear & Total \\
        \cmidrule(l){2-6}
        \multirow{4}{*}{\rotatebox[origin=c]{90}{\small Legal Expert}}
        & Likely & 12 & \cellcolor{gray!30} 1 & 0 & 13 \\
        & Unlikely & 2 & 14 & 5 & 21 \\
        & Not Clear & 12 & \cellcolor{gray!30} 13 & 6 & 31 \\
        \cmidrule(l){2-6}
        & Total & 26 & 28 & 11 & 65 \\
        \bottomrule 
    \end{tabular}\par
  \smallskip
  \begin{minipage}{\linewidth}
    \small\raggedright
    The rows show the original legal expert decision. The columns show the revised decision after the authors incorporated developer feedback from follow-up interviews. The shaded cells indicate model-predicted labels corresponding to high-risk disagreements.
    \end{minipage}
\end{table}

\begin{table}[t]
    \caption{Addressing Expert Uncertainty with Developer Feedback versus LLM Zero-Shot CoT Prompting}
    \label{table:conf_dev_llm}
    \centering
    \begin{tabular}{c cccc|c}
        \toprule
        & \multicolumn{1}{c}{} & \multicolumn{4}{c}{Language Model - GPT-5.5 (r=H)} \\
        & & Likely & Unlikely & Not Clear & Total \\
        \cmidrule(l){2-6}
        \multirow{4}{*}{\rotatebox[origin=c]{90}{\small Dev. Feedback}}
        & Likely & 1 & \cellcolor{gray!30} 0 & 0 & 1 \\
        & Unlikely & 9 & 1 & 1 & 11 \\
        & Not Clear & 0 & \cellcolor{gray!30} 0 & 6 & 6 \\
        \cmidrule(l){2-6}
        & Total & 10 & 1 & 7 & 18 \\
        \bottomrule 
    \end{tabular}\par
  \smallskip
  \begin{minipage}{\linewidth}
    \small\raggedright
    Out of 37 total data types where data is available from both developer feedback and LLM experiments, this matrix isolates the 18 data types where legal experts chose "Not Clear". The rows show the revised expert decision after the authors incorporated developer feedback from follow-up interviews. The columns indicate labels predicted by GPT-5.5 with high reasoning effort (r=H) and a single prompt without demonstrations. The shaded cells indicate model-predicted labels corresponding to high-risk disagreements.
    \end{minipage}
\end{table}


Developers often respond with descriptive statements, rather than inferential reasoning statements, when clarifying uncertainties in legal reasoning during follow-up interviews. Given these descriptive tendencies, we observe the benefits of targeted scaffolding for steering developer narration toward more productive lines of inquiry. Our results in Table~\ref{table:conf_developers} illustrate how attorneys rely on this developer narration to fulfill information needs about technical fact patterns, which are required for sound legal reasoning. Based on our findings and to address technical information needs, attorneys should anticipate developers' tendencies to respond with system descriptions and proactively shape these descriptions to optimally elicit tacit technical facts. Our methodology offers a clear pipeline for building developer-facing questions from legal reasoning grounded in the technical fact pattern. By first drafting a legal argument in the form of a reasoning trajectory about a concrete data type in the system, we isolate specific hypotheticals on which a legal conclusion depends. These hypotheticals optimally inform the narrative scaffolding for developer validation, since they explicitly connect legal reasoning to missing technical facts.

Interestingly, LLM responses are more conservative than the developers' when determining personal information among data types where legal experts were uncertain. The LLM methods we tested are more likely to flag data types as ``Likely" where developer feedback points to ``Unlikely". These false positives have implications for real-world settings where time and resources cannot be wasted on false alarms. For a subset of eighteen data types, we are able to compare how a human developer versus an LLM with zero-shot prompting resolves legal uncertainties when the attorney lacked sufficient context to make a conclusion. The two sides result in nearly opposite decisions, where developer validation yields ``Unlikely" and LLM decisions opt for ``Likely". These 10 cases of disagreement represent a majority of the data types and all trace back to the same software system: an AI-powered chatbot for querying financial documents. For these data types, the human developer states that the financial data provided to the system does not contain any sensitive personal information. In contrast, GPT-5.5 with zero-shot prompting assumes a more conservative, risk-averse stance and predicts these data types are likely to contain personal information. There are also six cases that remain ``Not Clear" across both the developer feedback and LLM labels, reaffirming the original legal expert uncertainty. These data types illustrate scenarios where the required technical fact pattern exceeds the scope of the developer's knowledge, which we discuss next.

We observe six unresolved cases where developers lack sufficient knowledge about the downstream use of their system and fail to clarify legal uncertainty. These scenarios highlight boundaries of developer responsibility with respect to third-party software, similar to high-profile cases like Tilting Point Media (2024)~\cite{TPM24}, Todd Snyder (2025)~\cite{TS25}, and Sephora (2022)~\cite{Sep22}. These cases place the burden of responsibility on developers, who are legally responsible for the proper configuration of third-party software development kits (SDKs). In our study, six data types remained unresolved and marked as ``Not Clear" even after additional developer evidence. These unresolved cases all come from the same software system, which is a Python utility package for applying low-level deltas to abstract data. Users of the package are other developers who can incorporate the utility software within their own downstream software systems. As a result, the developer of the upstream utility package was unable to provide additional evidence on what the abstract data represents or how it is used in relation to consumers and households. Those definitions and decisions were beyond the scope of his software system and depend on the larger use cases of how the package is applied by other developers. As demonstrated in Tilting Point Media and Sephora, these downstream developers bear the legal responsibility of CCPA compliance when configuring this utility and other third-party SDKs for their own software products.

\section{Threats to Validity}
\label{section:threats}
\textit{Construct validity} is the correctness of operational measures used to collect data, build theory and report findings from the data~\cite{Yin03}, and the extent to which an observed measurement fits a theoretical construct~\cite{SCC02}. To reduce this threat, we use the authoritative definition of personal information as defined by the CCPA~\cite{CCPA}. Our interview scripts, prompting templates, and legal analysis are all grounded on this definition. In this study, we created simulated legal reasoning using experts (three authors) with a combined 15 years in teaching software and privacy engineering and 10 years in teaching privacy law. We relied on simulated reasoning, because practicing attorneys who comment on real systems risk offering legal advice, which incurs legal obligations to the developers. To mitigate the risk that the legal reasoning was invalid, we decoupled the developer context and cross-checked the reasoning trajectories with practicing U.S. privacy attorneys, as described in Section~\ref{section:approach}. Among the generated data types, we sampled 65 types that we included in follow-on interviews with the developers to check the validity of those data types against the real system designs and to evaluate the technical interpretations of the types contained in the legal reasoning.

\textit{Internal validity} is the extent to which measured variables cause observable effects in the data~\cite{Yin03}. To avoid the threat the LLMs may have memorized software repositories, including issues, fixes and documentation outside of developer narration, we interviewed developers of non-public repositories. In contrast, we relied both on the LLMs memorization of legal priors related to CCPA compliance and we included the CCPA definition of personal information in the zero- and few-shot prompts. This learned context includes the laws, regulations, regulatory commentary and legal blogs, which are frequently created and posted by practicing attorneys online. We anticipate that new legal regulations that lack this kind of pre-training background, such as low-resource legal requirements or internal company compliance policies, may require a different approach.

\textit{External validity} determines the scope of environmental phenomena or domain boundaries to which the theory and findings generalize~\cite{Yin03}. In this study, we interviewed software developers enrolled in an academic software engineering program about a software project of their choosing. While several participants discussed work projects for their employer, many projects were individual, low-risk projects for academic capstones and University-sponsored hackathons. Consequently, the developer narration may be different from large-scale industry projects in several ways. First, the developers in this study likely had comprehensive knowledge of their software scope, whereas industry developers may have more varied understanding of the overall system depending on their responsibility scope. Second, the software studied in this paper may be less complex than industry projects, especially with regards to number of dependencies, transfers of data across geographic borders, and volume of users. 

\section{Conclusion}
\label{section:conclusion}
We illustrate the utility of an LLM-assisted framework for facilitating privacy consultations between lawyers and developers. We present an approach to automatically detect privacy signals in developer narration, which we use to clarify ambiguity in legal definitions and reduce vagueness in technical descriptions. Our methodology offers a pipeline for building developer-facing questions from legal reasoning grounded in a technical fact pattern. The results illustrate how our framework can improve privacy impact assessments by isolating legal information needs and scaffolding productive lines of inquiry across domain experts. 

This work extends AI-assisted software engineering beyond functional code generation to the less-studied problem of turning legal intent into software requirements. Privacy compliance is a cross-functional task in software development, dependent on expertise from both law and engineering. Our results suggest LLMs can bridge that domain gap by supporting productive information exchange between legal and engineering experts. Future work is required to determine effective interaction patterns between AI compliance agents and human stakeholders. More broadly, this work is a step toward LLM-assisted collaboration between lawyers and engineers on software compliance and legal requirements engineering.


\appendix

\begin{acks}
This research was funded in part by NSF Award \#2217572.

\end{acks}

\begin{ethics}
The research protocol to interview human subjects was reviewed, approved and monitored by an Institutional Review Board (IRB).


\end{ethics}

\begin{openscience}
We provide access to our research artifacts through an anonymous repository available at this link: \url{https://anonymous.4open.science/r/privacy-signals-1F9C/}. This includes raw interview transcripts, excerpts, and interview scripts. All identifying information has been redacted.


\end{openscience}

\begin{ai}
As part of our method design, LLM API calls are used to summarize empirical speech excerpts, extract data types, and generate definitions of these data types (see Section~\ref{section:approach}). We also evaluated LLM performance on the task of labeling whether data types qualify as personal information. Beyond the use of AI in our methodology, we will now describe our use of AI-based tools for producing this paper. 

We used Claude Code to create confusion matrices reported in Tables~\ref{table:conf_zeroshot}-\ref{table:conf_dev_llm}. We manually reviewed the code and cross-checked the totals. To facilitate attorney validation interviews, we built a simple user interface with Claude for presenting software systems to attorneys, included in our open science research artifacts. A generative AI tool was used to lightly edit the conclusion section for awkward phrasing. Lastly, we relied on Zoom's cloud recording transcription to generate transcripts from our interviews. All other writing, research strategy, and experimental design was completed by humans, without the use of AI-based tools.

\end{ai}


\vspace{12pt}

\section{Interview Procedure and Retention}
For interviews with software developers, participants were recruited using poster and e-mail invitations distributed on the University campus, as well as with an online post in a forum for a second University's graduate program in computer and information technology. Each interview lasted between 30-60 minutes and participants were paid \$35-50 for each interview. During each interview, participants were asked to describe their system at either a \textit{high-level} by recalling the system description from memory alone, which we call \textit{general narration}, or at a \textit{low-level} by walking through source code from their system's code repository, which we call \textit{technical narration}. The interviews were conducted via Zoom with audio-recording and transcription enabled. The audio was destroyed and the transcripts were later de-identified before inclusion in the research materials to investigate the automated method.

For attorney validation interviews, each interview with practicing attorneys lasted approximately 45 minutes and was conducted via Zoom with audio recording and transcription. The audio recordings were deleted once the transcripts were produced. The attorneys' assessments were collected independently of the ground truth annotations and were used to evaluate the legal reasoning approach, not to revise the ground truth dataset.

\newpage
\section{System Summarization Prompt}
\label{appendix:prompt0}
    \begin{lstlisting}[basicstyle={\scriptsize\ttfamily}]
### Introduction
You are an expert data flow analyst.

### Instructions
Below is an interview transcript excerpt that describes an Interviewer who is interviewing a Developer to learn about the Developer's system. 
Your task is to first read the excerpt and briefly summarize the system description in 100 words.

### Task
[TRANSCRIPT EXCERPT]
{excerpt}

[RESPONSE]
    \end{lstlisting}

\section{Data Type Extraction Prompt}
\label{appendix:prompt1}
    \begin{lstlisting}[basicstyle={\scriptsize\ttfamily}]
### Introduction
You are an expert data flow analyst.

### Instructions
Below is an interview transcript excerpt that describes an Interviewer who is interviewing a Developer to learn about the Developer's system. 
Your task is to first read the excerpt and identify all of the data flows among components in the system.

### Format
Respond with a JSON list in which each item in the list is a string describing a data type in the flows.
```json
[
    "..", "..", ..
]

### Task
[TRANSCRIPT EXCERPT]
{excerpt}

[RESPONSE]
        \end{lstlisting}

\section{Data Type Definition Generation Prompt}
\label{appendix:prompt2}
\begin{lstlisting}[basicstyle={\scriptsize\ttfamily}]
### Introduction
You are an expert software developer who writes textbooks for advanced computer science courses.

### Instruction
Read the following data type name and interview excerpt in which a developer is describing how their software system operates.
Respond with a brief 100-word definition of the data type.

### Task
[SYSTEM DESCRIPTION]
{summary}

[DATA TYPE]
{data_type}

[DEFINITION]
\end{lstlisting}

\section{Few-Shot Demonstration Template}
\label{appendix:prompt-few-shot-sub}
\begin{lstlisting}[basicstyle={\scriptsize\ttfamily}]
### Example {i}
[SYSTEM DESCRIPTION]
{summary}

[DEFINITION]
{definition}

[INTERVIEW EXCERPT]
{excerpt}

[REASONING]
{reasoning}

[DECISION]
{decision}
        \end{lstlisting}

\section{Few-Shot CoT Prompt}
\label{appendix:prompt-few-shot}
\begin{lstlisting}[basicstyle={\scriptsize\ttfamily}]
### Introduction
You are an expert in the definition of personal information as follows:
{legal_definition}

### Instruction
Read the following system description, data type definition, an interview excerpt with a developer who is describing the context of how the data is used in their system. 
Respond by briefly reasoning in 200 words or less about the data type and the context of its use in a system that relate to whether the data is or is not personal information.
Finally, respond with a decision if the data type is or is not personal information using one of: Likely, Unlikely or Not Clear

{demonstrations}

### Task
[SYSTEM DESCRIPTION]
{summary}

[DEFINITION]
{definition}

[INTERVIEW EXCERPT]
{excerpt}

[REASONING]
        \end{lstlisting}

\section{Prompts for Decomposed Approach}
\label{appendix:decomposed-prompts}
\subsection{Legal Definition Grounding Prompt} 
    \begin{lstlisting}[basicstyle={\scriptsize\ttfamily}]
### Introduction
You are an expert in the definition of personal information as follows:
{legal_definition}

### Instruction
Read the following overall developer description of a software system, the definition of a specific data type required by the system, and an interview excerpt with a developer who is describing the context of how that data type is collected, processed or shared by the system. Respond by grounding the data type in the context of the excerpt in 200 words or less by describing both the scenarios in which the data type is personal information and the scenarios in which the data type is not personal information.

### Task
[SYSTEM DESCRIPTION]
{summary}

[DEFINITION]
{data_type_definition}

[EXCERPT]
{interview_excerpt}

[GROUNDING]
\end{lstlisting}

\newpage
\subsection{Design Alternative Generation Prompt} 
   \begin{lstlisting}[basicstyle={\scriptsize\ttfamily}]
### Introduction
You are an expert software engineering who envisions different ways to design software.

### Instruction
Read the following data type, data type definition and grounding of the definition in a system context that describes how the data type is used in a software system. Respond by listing different design alternative designs in which the data is or is not personal information. Design alternatives should be complete sentences that summarize the design choice without headings.

### Format
```json
[
    {"alternative": ".."},
    {"alternative": ".."},
    ...
]
``

### Task
[DATA TYPE]
{data_type}

[DEFINITION]
{data_type_definition}

[GROUNDING]
{grounding}

[ALTERNATIVES]
        \end{lstlisting}

\newpage
\subsection{Design Practice Likelihood Prompt} 
   \begin{lstlisting}[basicstyle={\scriptsize\ttfamily}]
### Introduction

You are an expert software developer with experience in software design.

### Instruction

Read the following interview excerpt wherein a developer is describing their system and a design statement describing a possible system design. Respond by identifying whether the design statement is reasonably likely to be common practice in system design.
Response options include:
L) Likely: if the statement is **likely** to be common practice.
U) Unlikely: if the statement **unlikely** to be common practice.
Only respond with the letter L or U. 
Do not comment or elaborate.

### Task
[EXCERPT]
{interview_excerpt}

[DESIGN STATEMENT]
{design_alternative}

[RESPONSE]
        \end{lstlisting}

\end{document}